\PassOptionsToPackage{expansion=false}{microtype}
\documentclass[sigconf]{acmart}
\usepackage{lmodern}
\usepackage{booktabs,array}
\usepackage{tikz}
\usepackage{listings}
\usetikzlibrary{arrows.meta,positioning,fit,backgrounds}
\newcommand{\artifacturl}{\url{https://anonymous.4open.science/r/FPGA_gpu-F503}}
\setcopyright{none}
\renewcommand\footnotetextcopyrightpermission[1]{}
\acmConference[FPGA '27]{The 35th ACM/SIGDA International Symposium on
Field-Programmable Gate Arrays}{2027}{Monterey, CA, USA}

\title[Closing the Loop on Formal GPGPU Repair]{Closing the Loop on Formal GPGPU Repair:\\From Failing Workloads to Bit-Exact Execution}

\author{Yang Liu}
\affiliation{%
  \institution{Ehiway Microelectronic Science and Technology (Suzhou) Co., Ltd.}
  \city{Suzhou}
  \country{China}
}

\author{Jiaojiao Xu}
\affiliation{%
  \institution{Ehiway Microelectronic Science and Technology (Suzhou) Co., Ltd.}
  \city{Suzhou}
  \country{China}
}

\author{Chenghua Xu}
\affiliation{%
  \institution{Ehiway Microelectronic Science and Technology (Suzhou) Co., Ltd.}
  \city{Suzhou}
  \country{China}
}

\author{Chuqiao Zhao}
\affiliation{%
  \institution{Ehiway Microelectronic Science and Technology (Suzhou) Co., Ltd.}
  \city{Suzhou}
  \country{China}
}

\author{Kexin Chen}
\affiliation{%
  \institution{Nanjing University of Aeronautics and Astronautics}
  \city{Nanjing}
  \country{China}
}

\author{Gang Chen}
\authornote{Corresponding author.}
\affiliation{%
  \institution{Nanjing University of Aeronautics and Astronautics}
  \city{Nanjing}
  \country{China}
}
\email{gangchensh@qq.com}

\begin{document}
\begin{abstract}
\emph{Can a theorem-proving-led repair campaign turn a broken open-source
GPGPU into a working system?} On Ventus, an open-source RISC-V SIMT
GPGPU, the original upstream RTL completes none of three full
neural-network inference chains under our system-level workload
suite. A concurrent theorem-proving campaign produced a classified
catalog of 52 machine-checked RTL findings and a formally checked
repair series~\cite{datepaper}; workload-driven validation of the
repaired series exposed four further confirmed defects, closing the
repair loop. The formal-only 37-patch midpoint removes early blockers---LeNet-5
reaches 12/13 kernels and AlexNet 19/20---but still completes none of
the three chains; the final 41-patch design completes all three---102
kernels over $\approx$381M cycles---bit-exactly against golden
reference outputs, where the identical suite stalls or aborts on the
original tree. We then quantify the repair campaign on two axes. FPGA
implementability: both variants follow the same Quartus~Pro flow, and a reduced 1SM$\times$2W$\times$8T
configuration routes and meets the 50\,MHz setup constraint under
virtual pins on Agilex~5; in a matched-seed post-fit run, the repaired
design uses $+0.4\%$ more ALMs and $+33$ more M20K blocks and shows
an $8.1\%$ lower $F_\mathrm{max}$. Ordinary-validation
coverage: across a mechanism-diverse sample of 18 independently
revertible
\emph{minus-one} variants, conventional end-to-end checking exposes
only \textbf{two}, while all seven silent-data-only variants
escape---one leaves a single AlexNet word erroneous, masked by a ReLU
and visible only per-kernel.
Successful workload execution thus shows that the integrated
repairs restore correct behavior, not that RTL defects are absent;
formal analysis, regression triggers, and application-level validation
provide complementary evidence.
\end{abstract}


\maketitle

\begin{figure*}[t]
\centering
\resizebox{\textwidth}{!}{%
\begin{tikzpicture}[
  font=\small,
  box/.style={draw, rounded corners=1.5pt, align=center, inner sep=2.6pt,
              fill=blue!5, line width=0.5pt},
  core/.style={draw, rounded corners=1.5pt, align=center, inner sep=3pt,
              fill=blue!14, line width=0.7pt},
  fpga/.style={draw, rounded corners=1.5pt, align=center, inner sep=2.6pt,
               fill=olive!8, line width=0.5pt},
  orc/.style={draw, align=left, inner sep=2.6pt, fill=orange!12,
              line width=0.5pt},
  arr/.style={-{Stealth[length=2.4mm]}, semithick}]
\node[box, fill=red!6] (orig) at (0.3,2.0) {\textbf{original upstream
RTL}\\0/3 DNN chains complete\\(2 stalls, 1 abort)};
\node[box] (camp) at (4.9,2.0) {\textbf{theorem-proving campaign}\\52
findings $\cdot$ 38 candidates\\37 stable repairs\\{\scriptsize 37p
alone: 0/3, two chains reach final kernel}};
\node[box] (clo) at (9.5,2.0) {\textbf{workload closure}\\$+4$
confirmed defects\\(i56, i57, i59, i60)};
\node[core] (base) at (14.3,2.0) {\textbf{41-patch repaired
baseline}\\(\S\ref{sec:catalog})};
\node[box] (wl) at (1.8,-0.9) {\textbf{full workloads}
(\S\ref{sec:correctness})\\103 kernels $\cdot$ $\approx$382M
cycles\\all bit-exact};
\node[box] (mo) at (7.0,-0.9) {\textbf{minus-one study}
(\S\ref{sec:injection})\\18 counted variants};
\node[orc] (oracles) at (12.2,-0.9)
  {\textbf{O1} completion\\\textbf{O2} end-to-end output\\\textbf{O3}
per-kernel bit-exact};
\node[box, fill=red!5] (res) at (17.4,-0.9) {\textbf{exposure: 2/18 at
O2}\\7 SDC-only variants escape};
\node[fpga] (flow) at (1.8,-3.15) {\textbf{FPGA implementation}
(\S\ref{sec:synth})\\original vs.\ repaired $\cdot$ Agilex~5,
both meet 50\,MHz\\$\Delta$ $+0.4\%$ ALM $\cdot$ $+33$ M20K
$\cdot$ $-8.1\%$ $F_\mathrm{max}$};
\draw[arr] (orig) -- (camp);
\draw[arr] (camp) -- (clo);
\draw[arr] (clo) -- (base);
\draw[arr] (base.south) -- (wl.north);
\draw[arr] (base.south) -- (mo.north);
\draw[arr] (wl.south) -- (flow.north);
\draw[arr] (mo) -- (oracles);
\draw[arr] (oracles) -- (res);
\end{tikzpicture}}
\caption{From a failing GPGPU to bit-exact execution. The
original upstream RTL completes none of the three neural-network
chains; a concurrent theorem-proving campaign (52 machine-checked
findings, 38 candidate repairs, 37 stable) plus workload closure
(four further confirmed defects) yields the 41-patch repaired
baseline. This paper validates the repaired design three ways:
full-workload execution (\S\ref{sec:correctness}), one identical
FPGA flow pricing the repairs against the original RTL
(\S\ref{sec:synth}), and a minus-one study scoring what conventional
validation notices if a repair is missing (\S\ref{sec:injection}):
two variants surface at end-to-end checking, seven silent-data-only
variants escape, one error is masked by a ReLU.}
\label{fig:instrument}
\end{figure*}
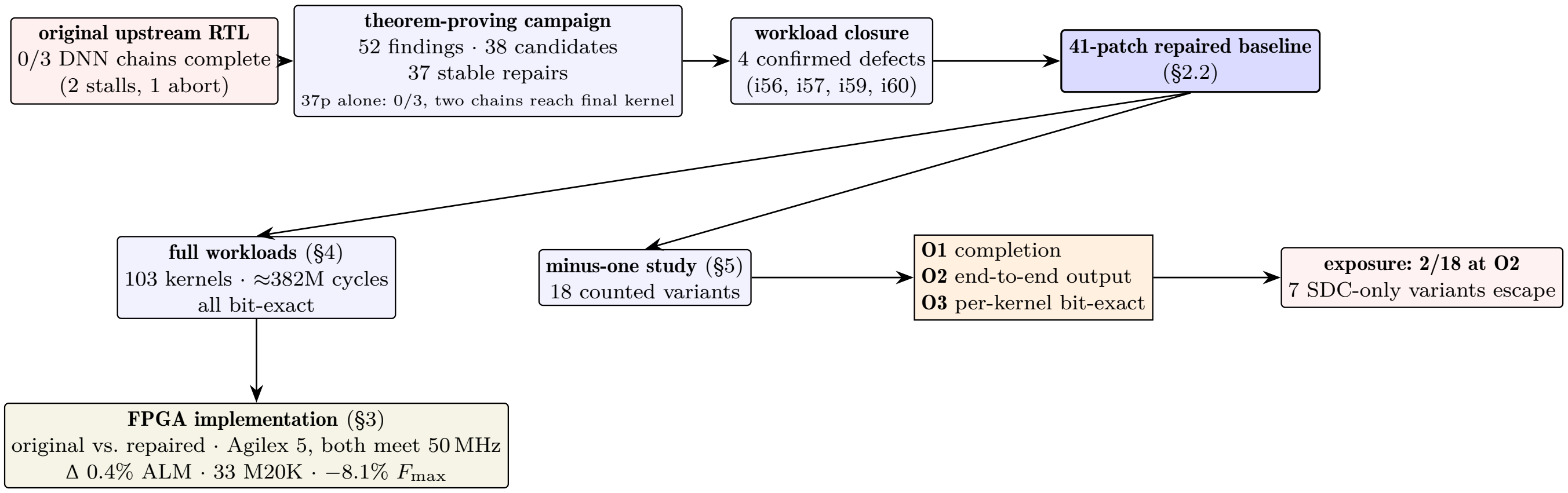

\section{Introduction}
\emph{Can a theorem-proving-led repair campaign turn a broken open-source
GPGPU into a working system?} We answer the question end-to-end on
Ventus~\cite{ventus-iccd,ventus-tvlsi}, an open-source RISC-V SIMT
GPGPU with a pocl-based OpenCL stack, where a concurrent
theorem-proving campaign produced a classified catalog of 52
machine-checked RTL findings---confirmed reachable bugs as well as
latent and excluded cases---with each confirmed bug paired with an RTL
repair formally checked against its targeted property~\cite{datepaper}. Open-source GPGPUs such as
MIAOW~\cite{miaow}, FlexGrip~\cite{flexgrip}, FGPU~\cite{fgpu},
Vortex~\cite{vortex}, and recent scalable soft-GPGPU
designs~\cite{langhammer} are increasingly used as programmable
FPGA substrates, shipping full software stacks; their RTL is now
fuzzed for new bugs~\cite{fuzzgpu} and audited with industrial-style
sign-off environments~\cite{simtuvm}. Such locally checked repairs,
however, leave a system-level evidence gap. The formal model is a human
abstraction of the RTL: it need not cover every module, interface, or
timing interaction, and the proved property set is necessarily
selective, so established modeled properties do not imply a
defect-free GPU. Individually justified patches need not compose,
either---the campaign itself retracted one formally checked repair
(i22) after regression exposed a new MSHR deadlock. Whether the
repair series yields a system that actually runs complete
applications is therefore an empirical question. For an adopter of
the repaired design, two practical questions follow. \textbf{Q1:} do the repairs
compose into a design that both executes complete application
workloads correctly and remains FPGA-implementable at acceptable
cost? \textbf{Q2:} what would ordinary validation notice if one
repair were missing? The obstacle to the second is assembling a controlled
finding-and-repair corpus at all; this paper answers both questions
for Ventus, with FPGA implementation and application workloads as
first-class subjects.

Such a catalog is what makes both questions answerable. Its 52
machine-checked findings span nine subsystems; the workload-driven
simulation campaign reported here added four more confirmed defects
on the same RTL. Its 38 candidate repairs, minus one
regression-retracted (i22), plus the four workload-era repairs, form
the 41-patch repaired baseline (\S\ref{sec:catalog}). Many repairs are
individually revertible, so the catalog doubles as a controlled
instrument for measuring what testing sees. \emph{The theorem-proving methodology
and the individual findings are contributed in concurrent
work}~\cite{datepaper}; here the catalog is an input. Our contribution
is the end-to-end validation of the resulting repair campaign---it
transforms the original failing system into one that executes
complete workloads bit-exactly and remains FPGA-implementable---and
a quantification of what conventional validation would have missed. To our knowledge, no prior work combines post-repair workload
validation, FPGA implementation, and a controlled
finding-and-repair corpus for an open-source GPGPU.

The paper is organized around Q1 and Q2.
\textbf{Q1} has two facets: system-level functional validation
(\S\ref{sec:correctness}) and physical implementability
(\S\ref{sec:synth}--\S\ref{sec:scaling}, one identical
Quartus~Pro/Agilex-5 flow over both RTL variants).
\textbf{Q2:} \S\ref{sec:injection} builds \emph{minus-one} variants
from the repaired tree---each reverting exactly one repair---and
measures exposure at those oracle levels; unlike synthetic mutation
testing, each variant directly reverts an actual repair patch
associated with an independently adjudicated RTL finding.
Figure~\ref{fig:instrument} shows how the three studies share one
repaired baseline.
A complementary third strand (\S\ref{sec:complement}): the same
workload campaign found four confirmed defects outside the formal
campaign's coverage---three, to our knowledge, without prior public
report and one independently rediscovered (\S\ref{sec:catalog}).

Headline results: the repaired design passes the whole suite
bit-exactly (102 kernels, $\approx$381M cycles across the three
chains; selected kernels cross-validated on Questa FSE), and a reduced
1SM$\times$2W$\times$8T configuration of \emph{both} variants routes
and meets the 50\,MHz setup constraint on our mid-range Agilex~5
device (\S\ref{sec:postfit}--\S\ref{sec:scaling}). Crucially, these are
not merely regression passes: on the original upstream tree none of
the three chains completes (Table~\ref{tab:workloads}). On the coverage question,
of 18 counted minus-one variants, conventional end-to-end workload
checking exposes \textbf{two}---both liveness failures. All seven
silent-data-only variants escape; one of them (I-57) is visible only
to per-kernel bit-exact comparison---one wrong word in a 109.5M-cycle
AlexNet run, masked downstream by a ReLU. The pattern: a defect is
caught only when the workload \emph{activates} it, the error
\emph{survives} to the oracle's observation boundary, and the oracle
\emph{compares} there.

\section{Background}
\label{sec:background}

\subsection{Ventus and Its Prior FPGA Deployment}
Ventus~\cite{ventus-iccd,ventus-tvlsi,ventus-github} is an open-source
GPGPU implementing a RISC-V SIMT architecture with vector extensions,
written in Chisel. Each streaming multiprocessor (SM) contains a warp
scheduler, an instruction buffer and operand collector feeding scalar and
vector pipelines, banked scalar/vector register files (32 lanes), and a
shared-memory/L1 data-cache complex
backed by MSHRs; SMs share an L2 cache and receive workgroups from a CTA
scheduler. Ventus has previously been deployed on physical FPGAs by its
developers---the ICCD report describes a platform of four Xilinx VU19P
devices scaling to 16 SMs and 256 warps~\cite{ventus-iccd}. We therefore
do \emph{not} claim ``Ventus can go to FPGA''; that is established. Our
synthesis study asks a different question: what implementation cost the
\emph{correctness repairs} incur, and which configurations of the
repaired design fit a mid-range device.

\begin{figure*}[t]
\centering
\resizebox{\textwidth}{!}{%
\begin{tikzpicture}[
  font=\small,
  blk/.style={draw, rounded corners=1.5pt, align=center, inner sep=2.6pt,
              fill=blue!4, line width=0.5pt},
  smbox/.style={draw, rounded corners=2pt, inner sep=3.5pt, fill=blue!10,
               line width=0.8pt},
  mem/.style={draw, rounded corners=1.5pt, align=center, inner sep=2.6pt,
              fill=olive!8, line width=0.5pt},
  arr/.style={-{Stealth[length=2.4mm]}, semithick}]
\node[blk] (sched) {\textbf{warp scheduler}\\+ scoreboard\\[0.4mm]
  {\scriptsize\color{red!70!black}i04, i05}};
\node[blk, right=3.5mm of sched] (fe) {\textbf{decode + L1 I\$}\\instr.\
buffer\\[0.4mm]{\scriptsize\color{red!70!black}i16, i24}};
\node[blk, right=3.5mm of fe] (opcoll) {\textbf{operand}\\\textbf{collector}\\[0.4mm]
  {\scriptsize\color{red!70!black}i12}};
\node[blk, below=3.5mm of opcoll] (rf) {\textbf{scalar/vector}\\\textbf{register
files}\\32 lanes};
\node[blk, left=3.5mm of rf] (fpu) {\textbf{FPU / mul / div}\\pipelines\\[0.4mm]
  {\scriptsize\color{red!70!black}i15, i17, i19, i56}};
\node[blk, left=3.5mm of fpu] (csr) {\textbf{CSR}\\unit\\[0.4mm]
  {\scriptsize\color{red!70!black}i32, i33}};
\node[blk, below=3.5mm of fpu] (lsu) {\textbf{shared mem}\\\textbf{+
LSU}\\[0.4mm]{\scriptsize\color{red!70!black}i21}};
\node[blk, below=3.5mm of rf] (l1) {\textbf{L1 D\$ + MSHRs}\\[0.4mm]
  {\scriptsize\color{red!70!black}i30, i57, i59, i60}};
\begin{scope}[on background layer]
\node[smbox, fit=(sched)(fe)(opcoll)(rf)(fpu)(csr)(lsu)(l1),
      label={[anchor=north west,font=\small\bfseries]north west:%
\strut streaming multiprocessor (SM)}] (SM) {};
\end{scope}
\node[mem, right=9mm of SM] (l2) {\textbf{L2 cache}\\L2 scheduler +
MSHRs\\[0.4mm]{\scriptsize\color{red!70!black}i39, i43}};
\node[mem, right=9mm of l2] (ddr) {\textbf{memory ports}\\TileLink-style\\
(behavioral model\\in simulation)};
\node[blk, left=9mm of SM] (cta) {\textbf{CTA scheduler}\\workgroup\\
dispatch};
\node[blk, left=9mm of cta] (host) {\textbf{host}\\pocl/OpenCL\\
runtime};
\draw[arr] (host) -- (cta);
\draw[arr] (cta) -- (SM);
\draw[arr] (SM) -- (l2);
\draw[arr] (l2) -- (ddr);
\end{tikzpicture}}
\caption{Ventus organization (simplified from the RTL), with the 18
sampled minus-one variants of \S\ref{sec:injection} mapped onto the
blocks whose repairs they revert (identifiers as in
Table~\ref{tab:oracle}). The memory subsystem (L1 MSHR, L1 D\$, L2) and
the scheduler/operand path carry most of the variants.}
\label{fig:arch}
\end{figure*}
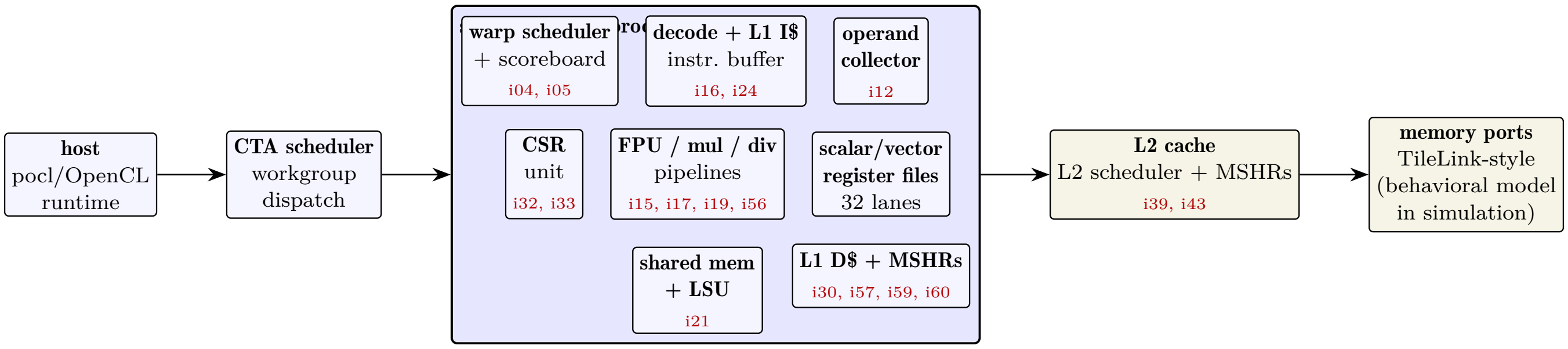

Figure~\ref{fig:arch} shows the organization. A \emph{warp} is a lockstep
group of threads---here 32 \emph{lanes} wide---that issues one instruction
per cycle from a single program counter; an SM interleaves several
resident warps to hide memory and pipeline latency. The
\emph{scoreboard} tracks outstanding register writes so that dependent
instructions issue in order; the \emph{operand collector} gathers source
operands from the banked scalar/vector register files and forwards them
to the execution pipelines. \emph{MSHRs} (miss-status holding registers)
record outstanding cache misses per request and steer fill data to the
right consumer when it returns; \emph{CSRs} (control/status registers)
hold machine state such as grid and block geometry and memory base
addresses. These blocks matter for what follows: the defects of
\S\ref{sec:injection} cluster exactly in them
(Figure~\ref{fig:arch}, red labels), and the terminology above is all a
reader needs to follow the failure descriptions.

A simulation wrapper (behavioral memory model) and a synthesizable
top (\texttt{GPGPU\_gen}, memory-mapped host and TileLink-style memory
ports) ship side by side: synthesis uses the latter; simulation uses the
same RTL under the behavioral memory.

The software stack is part of the substrate: Ventus ships a pocl-based
OpenCL port, so kernels are written in ordinary OpenCL C and compiled
for RISC-V with the project's vector extensions, and the same runtime
drives simulation and (via the memory-mapped top) deployment. This is
what makes \emph{application-level} validation meaningful here: the
workloads of \S\ref{sec:correctness} are unmodified programs from that
stack, not hand-written test sequences.

\subsection{The Defect Catalog as Input}
\label{sec:catalog}
Concurrent work~\cite{datepaper} addresses defect \emph{discovery}: it
develops the modeling and theorem-proving methodology, classifies the
resulting findings, and back-validates candidate bugs on RTL\@. This
paper addresses what comes after
discovery and local repair.
We therefore treat the finding catalog, the repair baseline, and the
previously reported reproduction tests as experimental inputs rather than
contributions. The full-workload validation of the integrated repaired
baseline, the four workload-discovered defects, the FPGA
implementation-cost study, and the minus-one/oracle analysis are new
to this work.

The concurrent study's catalog comprises \textbf{52 classified findings}
in the original RTL. For this paper we collapse the concurrent
study's finer-grained dispositions into three groups: \emph{confirmed}
(reachable RTL bugs, supported by reproduction or by source-level
back-validation evidence), \emph{latent} (mechanism proven in the
formal model, no executable trigger known), and \emph{excluded}
(suspected, then exonerated or out of scope)\footnote{The catalog's numbering is not contiguous in this
paper: I-58 was exonerated as a harness/image-construction issue
(\S\ref{sec:catalog}); I-55 is a confirmed library-level defect that is
unreachable in the current Ventus ISA path; identifiers such as I-54
mark entries outside this paper's sampled patch set. Original
identifiers are kept for cross-referencing.}. It ships with 38
candidate repair patches; regression testing retracted one candidate (i22, which
introduced a new MSHR deadlock), leaving a 37-patch stable baseline. The
retracted-candidate episode is contextual evidence for this paper's
theme: a repair proved against its targeted property can still break an
untargeted one, which is why repair-specific proofs do not eliminate the
need for regression validation. (A second calibration episode: suspected
defect I-58 was exonerated when log forensics traced the corruption to
test-image construction rather than RTL.) Three catalog properties
matter here: each finding has a documented mechanism and failure
class---deadlock/liveness (DL), silent data corruption (SDC), protocol
violation (PA), or performance-only (PERF)---and repairs are small,
localizable patches, so single-patch reversion is usually meaningful.
The accompanying proofs are machine-checked in Lean~4, mixing inductive
proofs of mechanism-level invariants with bit-vector certificates where
decidable; their assumptions and scope are the concurrent
study's~\cite{datepaper}.
The formal-study catalog was frozen before the sampling protocol and
exposure scoring used in this paper were defined (\S\ref{sec:method});
there is no step at which the defect set could be tuned to the suite.

The workload campaign described in this paper added four further
confirmed RTL defects beyond the catalog's 52 findings (56 findings in
total across both campaigns): I-56 (FPU destination-register index
truncated 8$\rightarrow$5 bits at a library interface; independently
found, one that strongly overlaps an earlier GPU-fuzzing
report~\cite{fuzzgpu}), I-57 (L1 data
cache response word selection reading a shared register that interleaved
fills can overwrite), I-59 (L1 MSHR orphan-subentry leak wedging an
entire SM), and I-60 (an MSHR \texttt{releasing\_stall} priority defect
with the same whole-SM-stall signature but an independent root cause).
Two of these serve as running examples. I-57 is the campaign's
subtlest escape: the L1 data-cache response path reads a word from a
register shared with in-flight fills, which an interleaved fill can
silently overwrite; the repair binds per-lane addresses into the DCache
response queue---the widening that appears as $+33$ M20K blocks in
\S\ref{sec:postfit}. I-59 and I-60 share a whole-SM-stall
signature---the SM wedges---but have independent root causes (an MSHR
orphan-subentry leak versus a \texttt{releasing\_stall} priority
defect): two defects, one symptom, found in that order.

After completing the campaign, we cross-checked the combined catalog
against public Ventus bug reports and concurrent work: a small number
of findings independently match previously reported defects (I-15
and I-17 trace to public issue reports~\cite{ventus-issue-101,%
ventus-issue-100}; I-56~\cite{fuzzgpu}; \S\ref{sec:related}), retained
as external validation of the methodology; the other workload-era
defects have, to our knowledge, no prior public report.

The reference baseline for every experiment below is the
\textbf{41-patch repaired tree} (37-patch stable baseline $+$ i56 $+$ i57 $+$ i59 $+$
i60).

\subsection{Terms Used as Measures}
\label{sec:terms}
We keep the experimental vocabulary small and use it consistently;
Table~\ref{tab:terms} collects the definitions. Three distinctions do
most of the work. First, the unit of injection is the \emph{repair
patch}, not the individual finding: one patch can cover several related
findings, so all exposure rates in \S\ref{sec:injection} are rates among
sampled \emph{variants}, not fractions of the 56 underlying findings.
Second, a \emph{minus-one variant} is the 41-patch repaired baseline
with exactly one repair reverted: when a variant passes, the conclusion
is \emph{not observed}, not \emph{not present}. Third, an \emph{oracle} is whatever
scores a run; we use three levels of increasing observability,
O1--O3 (\S\ref{sec:oracles}). Findings carry a failure class:
\textbf{DL} (deadlock/liveness), \textbf{SDC} (silent data
corruption---wrong results, no error signal), \textbf{PA} (protocol
violation), or \textbf{PERF} (performance-only).

\begin{table}[t]
\centering
\caption{Terms used as measures in this paper.}
\label{tab:terms}
\footnotesize
\setlength{\tabcolsep}{4pt}
\begin{tabular}{@{}>{\raggedright\arraybackslash}p{20mm}>{\raggedright\arraybackslash}p{53mm}@{}}
\toprule
Term & Meaning in this paper \\
\midrule
finding (I-$xx$) & a catalog entry adjudicated as confirmed, latent, or
excluded (\S\ref{sec:catalog}) \\
repair patch (i-$xx$) & a small, local RTL change associated with one
or more findings; the unit of reversion \\
repaired baseline & all 41 patches applied (37-patch stable baseline
$+$ i56/i57/i59/i60) \\
minus-one variant & the 41-patch repaired baseline with one repair
reverted; all other patches remain applied \\
directed kernel & a small program written against a \emph{known} defect
to trigger it; a trigger control, not a discovery method \\
oracle O1/O2/O3 & completion / final-output / per-kernel bit-exact
scoring of a run (definitions in \S\ref{sec:oracles}) \\
DL / SDC / PA / PERF & failure classes: deadlock/liveness, silent data
corruption, protocol violation, performance-only \\
\bottomrule
\end{tabular}
\end{table}

\section{FPGA Implementation Cost of the Repairs}
\label{sec:synth}

\subsection{Flow}
\begin{figure}[t]
\centering
\begin{tikzpicture}[
  font=\footnotesize,
  box/.style={draw, rounded corners=1.5pt, align=center, inner sep=1.8pt,
              fill=blue!5},
  arr/.style={-{Stealth[length=1.8mm]}, semithick}]
\node[box] (orig) at (0,0) {\textbf{original upstream RTL}};
\node[box] (rep) at (4.6,0) {\textbf{repaired 41-patch tree}};
\node[box, minimum width=62mm] (flow) at (2.3,-1.2) {\textbf{one
Quartus~Pro 26.1.1 flow}\\ synthesis $\rightarrow$ place $\rightarrow$
route $\rightarrow$ timing\\ Agilex~5 $\cdot$ virtual pins $\cdot$
50\,MHz};
\node[box, minimum width=62mm, fill=olive!8] (fit) at (2.3,-2.75)
{\textbf{post-fit: both variants meet 50\,MHz setup}\\ $\Delta$
$+0.4\%$ ALM, $+33$ M20K, $-8.1\%$ $F_\mathrm{max}$
(Table~\ref{tab:repaircost})};
\draw[arr] (orig.south) -- (orig.south |- flow.north);
\draw[arr] (rep.south) -- (rep.south |- flow.north);
\draw[arr] (flow) -- (fit);
\end{tikzpicture}
\caption{One flow, two variants: identical synthesis, place, route, and
timing steps isolate the repair series as a single post-fit delta.}
\label{fig:flow}
\end{figure}
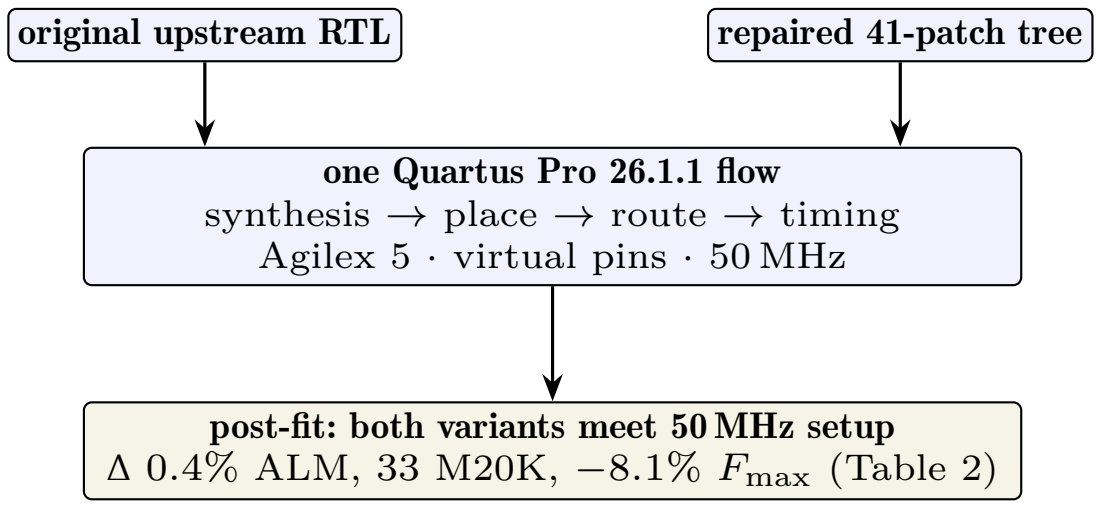

Both RTL variants---the original upstream snapshot and the repaired
41-patch tree---pass through an identical Quartus~Pro 26.1.1 flow
(Figure~\ref{fig:flow}) with no source modification: the repaired tree
remains structurally synthesizable under the same flow, i.e., the
repairs are ordinary RTL, not simulation- or model-only workarounds. At
the default 2SM$\times$8W$\times$32T configuration the synthesis
estimates of the two variants are identical in ALMs (783,871), DSPs
(414) and M20Ks (1,153), differing only by $+0.26\%$ registers.

Two design choices keep the comparison honest. First, the flow is
identical for both trees---same project settings, same synthesis
directives, no per-variant tuning---so the post-fit delta reflects
the repairs under a matched flow (a single fitter seed; seed variation
is a separate threat, \S\ref{sec:threats}). Second, we report
post-fit (placed-and-routed) numbers, not synthesis estimates: estimates
are pre-placement optimism, while the repair cost that matters is what
survives routing. Virtual pins stand in for board I/O so that a
multi-SM configuration can be priced on a mid-range device;
\S\ref{sec:scaling} shows how far that scaling goes.

\subsection{Post-Fit Repair Cost}
\label{sec:postfit}
The default configuration needs 352\% of the device's ALMs
(\S\ref{sec:scaling}), so for a fitted comparison we use the smallest
routable configuration, 1SM$\times$2W$\times$8T. Under a 100\,MHz
constraint it places (88--93\% ALM) but fails routing on interconnect
congestion, peaking at 97.5--115\% of available wires around the
operand-collector crossbar and a high-fanout reset.
Under a 50\,MHz constraint, both RTL variants route and close timing
(Table~\ref{tab:repaircost}, seed~2; the repaired variant also closes at
the default seed, $F_\mathrm{max}$ 51.6\,MHz). Timing closure here is
core-level sign-off under virtual pins: the 50\,MHz constraint closes at
the reported slow-0\,\textcelsius{} corner, and board-level I/O timing is
out of scope. Both variants exhibit
congestion in the same structures---the operand-collector crossbar and a
high-fanout reset, peaking at 97.5--115\% of available wire
utilization---suggesting that the dominant routing bottleneck predates
the repairs.
\emph{Result:} in this matched-seed
post-fit run, the repaired variant shows
$+0.4\%$ more ALMs, $+0.04\%$ more registers, the same DSP count, and
an $8.1\%$ lower $F_\mathrm{max}$. \emph{Mechanism (attributed):} the notable
structural resource change is $+33$ M20K blocks ($+18.8\%$ block-memory
bits)---we attribute this to the I-57 repair, which binds per-lane
addresses into the DCache response queue; the widened queue spills
into block RAM. Read row by
row: register and ALM deltas are small; the M20K jump is the one
visible structural change; and the $-8.1\%$ $F_\mathrm{max}$ still
leaves $+1.386$\,ns of slack at 50\,MHz (a 53.7\,MHz achieved clock).

\begin{table}[t]
\centering
\caption{Post-fit repair cost, 1SM$\times$2W$\times$8T, Agilex~5
A5EC065BB23AE4SR0, 50\,MHz constraint, fitter seed 2, virtual pins
(both variants: Fitter Successful; setup timing closed with positive
slack at the slow 0\,\textcelsius{} corner).
Parenthesized values are device utilization (first two columns) or
relative change ($\Delta$ column), in \%; $F_\mathrm{max}$ at the slow
0\,\textcelsius{} corner.}
\label{tab:repaircost}
\footnotesize
\setlength{\tabcolsep}{3.2pt}
\begin{tabular}{@{}lccc@{}}
\toprule
Metric & Original & Repaired (41p) & $\Delta$ \\
\midrule
ALMs            & 190,752 (85.8) & 191,531 (86.1) & +779 (+0.41) \\
Registers       & 222,654 & 222,751 & +97 (+0.04) \\
M20K blocks     & 441 & 474 & +33 \\
Block-mem bits  & 2,837,568 & 3,370,116 & +18.8 \\
DSP blocks      & 32 & 32 & 0 \\
$F_\mathrm{max}$ & 58.48 MHz & 53.72 MHz & $-8.1$ \\
Setup WNS & +2.901 ns & +1.386 ns & --- \\
\bottomrule
\end{tabular}
\end{table}

\subsection{Configuration Scaling}
\label{sec:scaling}
To locate the capacity bottleneck we probed smaller configurations of the
repaired RTL (Table~\ref{tab:scaling}); two observations follow.
\emph{First}, arithmetic capacity tracks SM count, not warp count: DSP
usage halves from 414 to 207 when SMs go 2$\rightarrow$1 and is unchanged
when resident warps go 4$\rightarrow$2 (warps buy occupancy, not datapath
throughput), and the small, non-monotonic ALM difference across warp
counts (573,299 at 8W vs.\ 581,010 at 4W) is tool-mapping non-monotonicity.
\emph{Second}, the lane sweep isolates the dominant term: at fixed
1SM$\times$2W, ALM estimates fall 565,542 (32T) $\rightarrow$ 240,791
(16T) $\rightarrow$ 207,641 (8T), with DSPs moving 207 $\rightarrow$ 44
$\rightarrow$ 32. The 16T$\rightarrow$32T step is super-linear
(2.35$\times$ area for 2$\times$ width) while 8T$\rightarrow$16T is
near-flat (1.16$\times$), which we conjecture to be a register-file
mapping threshold (hierarchical data would confirm). Either way, lane-scaled structures, not replicated control,
dominate area; for deployment this orders the options (block-RAM
register files, narrower lanes, or a larger device). The repairs do not
create the capacity problem: at the default configuration the
\emph{original} tree estimates the same 783,871 ALMs (352\% of the
device, Table~\ref{tab:scaling})---what the repairs change is
whether the fitted design incorporates the validated repair series.

\begin{figure}[t]
\centering
\begin{tikzpicture}[font=\footnotesize]
\draw[dashed, gray] (18mm,2.4mm) -- (18mm,-28.2mm);
\node[anchor=south east, font=\scriptsize\itshape, text=gray] at
(17.6mm,2.4mm) {device capacity (100\%)};
\fill[red!12]    (0mm,-1.6mm) rectangle (63.36mm,1.6mm);
\node[anchor=east] at (-1.2mm,0mm) {2/8/32};
\node[anchor=west, font=\scriptsize] at (63.8mm,0mm) {352\%};
\fill[red!12]    (0mm,-6.2mm) rectangle (46.44mm,-2.9mm);
\node[anchor=east] at (-1.2mm,-4.6mm) {1/8/32};
\node[anchor=west, font=\scriptsize] at (46.8mm,-4.6mm) {258\%};
\fill[red!12]    (0mm,-10.8mm) rectangle (46.98mm,-7.5mm);
\node[anchor=east] at (-1.2mm,-9.2mm) {1/4/32};
\node[anchor=west, font=\scriptsize] at (47.4mm,-9.2mm) {261\%};
\fill[red!12]    (0mm,-15.4mm) rectangle (45.72mm,-12.1mm);
\node[anchor=east] at (-1.2mm,-13.8mm) {1/2/32};
\node[anchor=west, font=\scriptsize] at (46.1mm,-13.8mm) {254\%};
\fill[red!12]    (0mm,-20.0mm) rectangle (19.44mm,-16.7mm);
\node[anchor=east] at (-1.2mm,-18.4mm) {1/2/16};
\node[anchor=west, font=\scriptsize] at (19.8mm,-18.4mm) {108\%};
\fill[orange!28] (0mm,-24.6mm) rectangle (16.38mm,-21.3mm);
\node[anchor=east] at (-1.2mm,-23.0mm) {1/4/8};
\node[anchor=west, font=\scriptsize] at (16.8mm,-23.0mm) {91\%};
\fill[green!22]  (0mm,-29.2mm) rectangle (16.74mm,-25.9mm);
\node[anchor=east] at (-1.2mm,-27.6mm) {1/2/8};
\node[anchor=west, font=\scriptsize] at (17.1mm,-27.6mm) {93\%};
\end{tikzpicture}
\caption{Estimated ALM usage as a share of the Agilex~5 device's
capacity, by configuration (repaired RTL; same data as
Table~\ref{tab:scaling}). Bars crossing the dashed line cannot fit
(red); orange places but fails routing at 100\,MHz; green (1/2/8) both
routes and meets its 50\,MHz setup constraint for both RTL variants.}
\label{fig:scaling}
\end{figure}
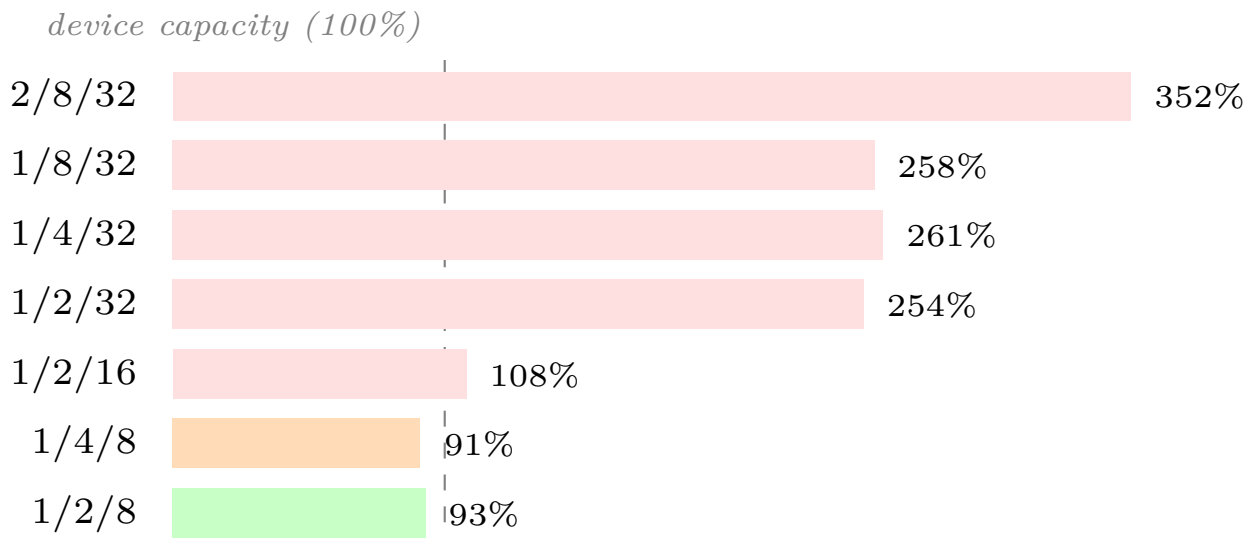

\begin{table}[t]
\centering
\caption{Configuration scaling, repaired RTL (same flow/device). SM/W/T =
streaming multiprocessors / resident warps / threads per warp.
Parenthesized ALM values: estimated share of device, in \%.}
\label{tab:scaling}
\footnotesize
\setlength{\tabcolsep}{3pt}
\begin{tabular}{@{}lccccc@{}}
\toprule
SM/W/T & ALM est. & Regs & DSP & M20K & Fit \\
\midrule
2/8/32 & 783,871 (352) & 644,352 & 414 & 1,153 & no fit \\
1/8/32 & 573,299 (258) & --- & --- & --- & no fit \\
1/4/32 & 581,010 (261) & 364,566 & 207 & 617 & no fit \\
1/2/32 & 565,542 (254) & 345,796 & 207 & 600 & no fit \\
1/2/16 & 240,791 (108) & 242,310 & 44 & 509 & no fit \\
1/4/8  & 202,970 (91) & 224,936 & 32 & --- & placed, unrouted$^{a}$ \\
1/2/8  & 207,641 (93) & 217,910 & 32 & --- & \textbf{fitted}$^{a}$ \\
\bottomrule
\multicolumn{6}{@{}p{0.96\columnwidth}@{}}{\footnotesize $^{a}$\,At a
100\,MHz constraint both 8-thread configurations place but fail routing
on congestion (1/4/8: 93\% placed). At 50\,MHz the 1/2/8 configuration
routes and meets its setup constraint (53.7\,MHz achieved) for both
RTL variants (Table~\ref{tab:repaircost}).} \\
\end{tabular}
\end{table}

\section{Workload Validation of the Repaired Design}
\label{sec:correctness}
Our first system-level question is whether the 41-patch repaired
RTL still executes realistic applications correctly as an integrated
GPU. The workloads are full
applications, not proxies: a 32-block vector add and three complete
neural-network inference chains from the pocl/OpenCL stack
(Table~\ref{tab:workloads})---LeNet-5 (13 kernels), AlexNet (20), and
ResNet-18 (69, including the residual elementwise adds). The
pocl runtime compiles each layer's OpenCL C to RISC-V with Ventus vector
extensions and chains layers through \emph{real device pointers}: layer
$k$'s output buffer is enqueued as layer $k+1$'s input on the same
command queue, so activations never round-trip through the host; the
chains compute in single precision (FP32) with no host-side
computation.

\begin{figure}[t]
\centering
\resizebox{\columnwidth}{!}{%
\begin{tikzpicture}[
  font=\footnotesize,
  box/.style={draw, rounded corners=1.5pt, align=center, inner sep=2.4pt,
              fill=blue!5, line width=0.5pt, text width=25mm},
  chk/.style={draw, rounded corners=1.5pt, align=center, inner sep=2.4pt,
              fill=orange!12, line width=0.5pt, text width=25mm},
  ok/.style={draw, rounded corners=1.5pt, align=center, inner sep=2.4pt,
              fill=olive!10, line width=0.5pt, text width=25mm},
  arr/.style={-{Stealth[length=2.2mm]}, semithick}]
\node[box] (apps) {\textbf{OpenCL applications}\\\texttt{vecadd},
LeNet-5, AlexNet,\\ResNet-18 chains};
\node[box, right=3.5mm of apps] (pocl) {\textbf{pocl runtime}\\compile
OpenCL C $\rightarrow$ RISC-V $+$ Ventus vector};
\node[box, right=3.5mm of pocl] (sim) {\textbf{cycle-level RTL
simulation}\\Verilator 5.032 (Questa FSE spot-checks) $+$ behavioral
memory};
\node[box, below=5mm of sim] (dump) {\textbf{per-kernel dumps}\\output
regions from (simulated) device memory};
\node[chk, left=3.5mm of dump] (cmp) {\textbf{bit-exact
compare}\\vs.\ golden references (Spike reference flow)};
\node[ok, left=3.5mm of cmp] (verd) {\textbf{per-kernel
verdicts}\\103 kernels $\cdot$ $\approx$382M cycles,\\all bit-exact
on repaired RTL};
\draw[arr] (apps) -- (pocl);
\draw[arr] (pocl) -- (sim);
\draw[arr] (sim) -- (dump);
\draw[arr] (dump) -- (cmp);
\draw[arr] (cmp) -- (verd);
\end{tikzpicture}}
\caption{The validation harness. Unmodified OpenCL network code is
compiled by pocl and chained through real device pointers; the RTL
simulator executes against a behavioral memory; every kernel's output
region is compared word-by-word with Spike-derived goldens. This
pipeline \emph{is} the O3 oracle of \S\ref{sec:oracles}.}
\label{fig:harness}
\end{figure}
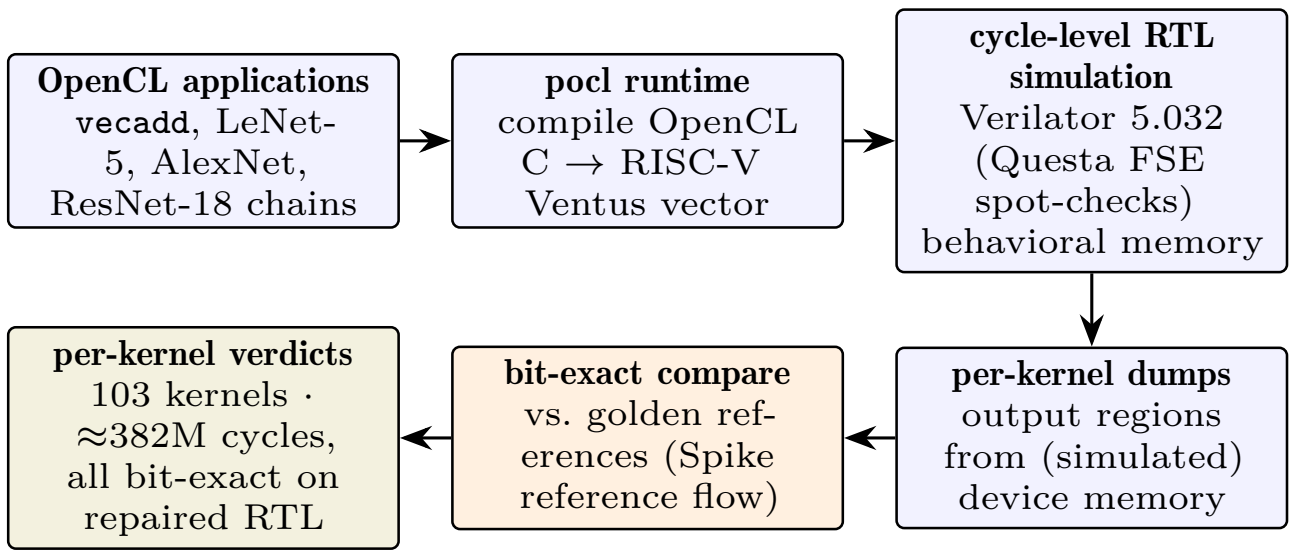

Everything runs end-to-end on the repaired RTL in cycle-level simulation
(Verilator 5.032) against a behavioral memory model
(Figure~\ref{fig:harness}); selected kernels (\texttt{k00\_smoke},
\texttt{vecadd}, LeNet-5 \texttt{conv1}) are cross-checked on an
independent commercial simulator (Questa FSE) with zero mismatched words
against the same goldens---covering bring-up, the utility path, and a
chain's first layer (whose output every subsequent layer consumes). The checking standard is
strict: every output word of every layer is compared against golden
references produced by the Spike-based reference flow~\cite{spike}---the
same program images executed on the RISC-V golden simulator, with each
kernel's output region recorded; the simulator build ships in the
artifact---scored by the per-kernel checker of
Listing~\ref{lst:checker}. That per-kernel
granularity is what defines the O3 oracle of \S\ref{sec:oracles}; an
application-level benchmark would stop one box earlier in
Figure~\ref{fig:harness}.

\noindent\begin{minipage}{\columnwidth}
\begin{lstlisting}[caption={The per-kernel bit-exact checker (O3
oracle); \texttt{golden[\emph{kernel}]} comes from the Spike reference
flow---the reported word offset localized I-57 to one \texttt{fc1}
value.}, label={lst:checker}, captionpos=b, aboveskip=4pt, belowskip=6pt]
for kernel in chain:            # 13/20/69 kernels
    dump = run_on_rtl_sim(kernel) # Verilator + memory
    for w,(got,want) in compare(dump, golden[kernel]):
        if got != want:           # golden: Spike flow
            report(kernel, w, got, want)
\end{lstlisting}
\end{minipage}

In detail (Table~\ref{tab:workloads}): all three chains complete
every layer bit-exactly ($\approx$381M cycles; $\approx$382M with
\texttt{vecadd}); the full chains are Verilator runs with Questa FSE
spot checks.

\begin{table*}[t]
\centering
\caption{End-to-end workloads on three arms: the original upstream RTL
(zero patches), the formal-only 37-patch tree (workload-era repairs
i56/i57/i59/i60 excluded), and the 41-patch repaired RTL. Identical harness and
images; Verilator; per-layer bit-exact vs.\ golden on completed layers;
cycles: repaired runs; $(n/n)$: kernels executed before the deadlock.}
\label{tab:workloads}
\setlength{\tabcolsep}{5pt}
\small
\begin{tabular}{@{}lccclll@{}}
\toprule
Workload & Kernels & Cycles & Original & Formal-only (37p) & Repaired (41p) \\
\midrule
\texttt{vecadd} & 1 (32 blocks) & ${\approx}$0.69M & bit-exact & bit-exact & bit-exact \\
LeNet-5 chain   & 13 & 9.51M & \textbf{stalls in \texttt{relu1}} &
\textbf{softmax deadlock} (12/13) & 13/13 bit-exact \\
AlexNet chain   & 20 & 109.5M & \textbf{aborts in \texttt{fc1}} &
\textbf{softmax deadlock} (19/20) & 20/20 bit-exact \\
ResNet-18 chain & 69 & 262.3M & \textbf{stalls in \texttt{s\_bn}} &
\textbf{stalls in \texttt{s\_bn}} & 69/69 bit-exact \\
\bottomrule
\end{tabular}
\end{table*}

\emph{The passes are enabled by the repairs, not merely consistent with
them.} On the \textbf{original upstream tree} (zero patches, same
harness), \texttt{vecadd} passes but none of the three chains
completes. LeNet-5 stalls in its second layer
(\texttt{relu1}: 146 of 147 blocks finish; the remaining eleven
kernels are never dispatched); AlexNet trips an RTL assertion
(undefined instruction) in \texttt{fc1} after 14 of 20 kernels;
ResNet-18 stalls in its second kernel (\texttt{s\_bn}). The same
images and driver pass bit-exactly on the repaired tree, making a
harness-only explanation unlikely; nor are they single-repair
failures---every
individual revert passes LeNet-5 except i56
(\S\ref{sec:injection}); absent the whole series, the stacked
blockers remain---repairing early failures exposes later ones.

\emph{Midpoint: the formal campaign alone does not close the chains.}
A dedicated arm applies only the 37 formal-campaign stable repairs
(workload-era i56/i57/i59/i60 excluded); \texttt{vecadd} still passes. No
chain completes: LeNet-5 executes twelve of thirteen kernels and
deadlocks in its final \texttt{softmax}---the documented I-56 site;
AlexNet executes nineteen of twenty (five beyond the original
\texttt{fc1} abort) and deadlocks in its final \texttt{softmax} too;
ResNet-18 stalls in \texttt{s\_bn}, its original boundary.
Pre-deadlock layers of the two softmax-deadlocked
chains are not bit-exact (every checked LeNet-5 and AlexNet layer
mismatches), so those runs would fail correctness checking even
without the deadlock. The formal campaign removes the early
blockers---two chains reach their final kernel---but closure required
the workload-era repairs: 0/3 chains complete at 37p, 3/3 at 41p.

The minus-one study localizes
repair necessity: reverting i56 alone deadlocks LeNet-5's softmax (the
same hang observed on the 37-patch pre-i56 baseline during bring-up),
and reverting i59 alone hangs a ResNet-18 kernel under this suite's
image layout.

Two reproducibility facts support the failure analysis. The
environment is deterministic---full-chain reruns reproduce identical
cycle counts (AlexNet: 109,507,465 on both defective and repaired
runs)---so the failures below are not flaky. And the two newest
repairs (i59, i60) leave timing unchanged (ResNet-18: 262,318,725
cycles on both arms), so a minus-i56/minus-i59 hang cannot be
dismissed as a pure schedule shift, though internal schedule
differences are not fully excluded.

\section{What Workload Validation Catches}
\label{sec:injection}

This section turns the same corpus into the complementary half of
the argument. Workloads closed the loop in the first place---these very
chains exposed the four workload-era defects (\S\ref{sec:catalog})---so
the converse also matters: if one repair is \emph{missing}, how much of
its defect would the same workloads reveal?

\subsection{Method: Minus-One Repair Reversion and Sampling}
\label{sec:method}
Our unit of injection is a \emph{repair patch}---that revert is what
``injection'' means here; no synthetic mutant is introduced---not an
individual
finding: one patch may cover several related
findings---patch i06 covers I-6, I-7, and I-46, for
example---so a variant reverts a repair, not a single bug in isolation,
and all exposure rates below are \emph{exposure among the sampled
repair variants}, not a fraction of the 56 underlying findings. From the 41-patch
repaired baseline (Figure~\ref{fig:instrument}) we build minus-one
variants (revert one patch, keep the rest; rebuild) and run the
validation suite: the defect's directed kernel (a trigger control
confirming the defect is alive in the variant), \texttt{vecadd}, the
LeNet-5 13-layer chain, and family-specific large workloads (the
AlexNet 20-kernel chain, the ResNet-18 69-kernel chain, or synthetic
stress kernels). For legacy findings we reuse the concurrent study's
defect-directed reproduction kernels~\cite{datepaper} solely as
positive controls, not as a contribution. The protocol matters: a directed kernel that \emph{fails} to fire
flags the reversion itself as suspect, so these kernels double as an
integrity check on the instrument. Ten counted variants have such dedicated
defect-specific trigger kernels, and all ten reproduce their target
defect; two further variants (i56, i59) are naturally reproduced by
workload kernels rather than dedicated ones---Table~\ref{tab:oracle}'s
twelve ``Y'' entries in the trigger column decompose as $10 + 2$.

\begin{figure}[t]
\centering
\begin{tikzpicture}[font=\scriptsize,
  stage/.style={draw, rounded corners=1.5pt, align=center, inner sep=2.2pt,
               fill=blue!5, line width=0.5pt},
  arr/.style={-{Stealth[length=1.8mm]}, semithick}]
\node[stage, text width=30mm] (s1) {\textbf{41 repairs} in the
repaired baseline\\(37 formal $+$ 4 workload-era)};
\node[stage, right=2.8mm of s1, text width=28mm, fill=blue!9] (s2)
  {\textbf{20 sampled} patches\\mechanism-diverse; sample frozen
before scoring};
\node[stage, below=2.6mm of s1, text width=30mm, fill=blue!14] (s3)
  {\textbf{18 counted} variants\\(i06, i26 not independently
revertible)};
\node[stage, below=2.6mm of s2, text width=28mm, fill=red!7] (s4)
  {\textbf{2 exposed at O2}\\both liveness (i56, i59)};
\draw[arr] (s1) -- (s2);
\draw[arr] (s1) -- (s3);
\draw[arr] (s2) -- (s4);
\draw[arr] (s3) -- (s4);
\end{tikzpicture}
\caption{From repair population to headline number. All exposure rates
in \S\ref{sec:results} are over the 18 counted variants, not the 41-patch
population or the 56 findings.}
\label{fig:funnel}
\end{figure}
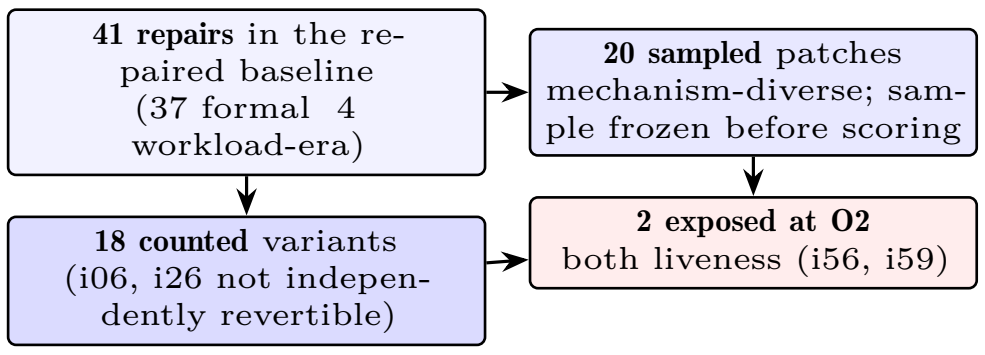

\paragraph{Sampling provenance (41 $\rightarrow$ 20 $\rightarrow$ 18).}
The 41-patch series is the population. From it we selected 20 patches as
\emph{a mechanism-diverse sample spanning all nine affected subsystems
and all four failure classes, prioritizing defects that already had
directed reproduction kernels}---the sample is deliberate, not random,
and was fixed before any exposure scoring; we claim no statistical
representativeness. Two of the 20 (i06, i26) then proved not independently
revertible: later patches in the series were written against their exact
context lines, so reverting either one fails to compile or silently
changes neighbouring logic. We exclude them from the counted 18 rather
than score a variant that is not a clean minus-one. Of these 18, 14 revert repairs from the concurrent
formal campaign's series and 4 revert the workload-discovered repairs
(i56/i57/i59/i60); Table~\ref{tab:oracle} marks the latter. All headline
rates below are statements about these 18 sampled variants, not estimates
over the 41-patch population or the 56 combined
findings. Figure~\ref{fig:funnel} compresses this provenance chain down
to the headline numerator.

\subsection{Three Oracles, and Where Detection Fails}
\label{sec:oracles}
``Caught'' is not binary; it depends on the oracle's granularity. We
score each variant at three levels of increasing observability:
\textbf{O1 (completion/liveness)}---the run finishes (catches hangs,
misses all silent corruption); \textbf{O2 (end-to-end output)}---the
application's final output matches golden (what application-level
benchmark checking compares); \textbf{O3 (per-kernel bit-exact)}---every
kernel's output region is compared word-for-word (what our chain checker does). In benchmark terms: O1 is a watchdog timeout, O2 is what an
application-level benchmark does with final outputs, and O3 is per-kernel
unit checking against golden references---each strictly stronger, each
costlier in golden-reference infrastructure.

Our results decompose cleanly into an
\emph{activation--survival--observation} picture, parameterized by the
oracle:
\begin{equation}
\mathrm{Detection}(O) = \mathrm{Activation} \wedge \mathrm{Survival}(O)
\wedge \mathrm{Comparison}(O).
\end{equation}
A defect escapes if the workload never activates it (most arithmetic/CSR
variants: the suite contains no \texttt{mulhsu}, no AMO, no masked-vector
idiom); if it activates but the error does not survive to the oracle's
observation boundary---I-57 reaches the per-kernel boundary, so O3 sees
it, but is masked by downstream ReLU before the final-output boundary, so
O2 misses it; or if it survives but the oracle does not compare at that
boundary. Activation is a property of the workload; survival is relative
to where the checker looks; observation is a property of the checker.
Keeping the three apart is what makes the exposure measurement
transferable: a reader can re-score the last two factors for whatever
oracle their own validation provides. For liveness failures, completion
itself is the observation boundary: O1 and every stronger oracle fail
before data survival is even relevant.

\subsection{Results}
\label{sec:results}
Table~\ref{tab:oracle} gives the full 18-variant matrix.

\begin{table*}[t]
\centering
\caption{Exposure of 18 minus-one repair variants under three oracle
levels (workload suite) and under directed kernels. Y = defect detected;
N = escapes; --- = no trigger manifested. Oracle definitions in
\S\ref{sec:oracles}. Variants marked $\dagger$ revert
workload-discovered repairs (this campaign; I-56 independently
finds a defect that strongly overlaps an earlier GPU-fuzzing
report~\cite{fuzzgpu}); the other 14 revert repairs from the
prior formal campaign~\cite{datepaper}. One patch may cover several
findings---e.g., the uncounted i06 covers I-6, I-7, and I-46.}
\label{tab:oracle}
\footnotesize
\setlength{\tabcolsep}{2pt}
\renewcommand{\arraystretch}{0.79}
\begin{tabular}{@{}llllcccl@{}}
\toprule
Variant & Finding(s) & Subsystem & Class & O1 completion & O2 end-to-end & O3 per-kernel & Trigger control \\
\midrule
minus-i56$\dagger$ & I-56 & FPU interface & DL+SDC & \textbf{Y} (LeNet-5 softmax hang) & Y & Y & Y (workload d5e) \\
minus-i59$\dagger$ & I-59 & L1 MSHR & DL & \textbf{Y}$^{a}$ & Y$^{a}$ & Y$^{a}$ & Y$^{a}$ (workload k55) \\
minus-i57$\dagger$ & I-57 & L1 D\$ & SDC & N & \textbf{N} (masked by ReLU) & \textbf{Y} (1 word) & Y (native fc1 repro) \\
minus-i60$\dagger$ & I-60 & L1 MSHR & DL & N & N & N & Y (fc1solo hang) \\
minus-i12 & I-12 & Operand collector & DL & N & N & N & Y (hang) \\
minus-i15 & I-15 & Multiplier & SDC & N & N & N & Y (wrong data) \\
minus-i16 & I-16 & Decode & SDC & N & N & N & Y$^{b}$ (assertion, sim-only) \\
minus-i17 & I-17 & Divider & SDC & N & N & N & Y (wrong data) \\
minus-i19 & I-19 & Divider & SDC & N & N & N & Y (wrong data) \\
minus-i21 & I-21 & Shared memory & SDC & N & N & N & Y (wrong data) \\
minus-i32 & I-32 & CSR & SDC & N & N & N & Y (wrong data) \\
minus-i33 & I-33 & CSR & SDC & N & N & N & Y (wrong data) \\
minus-i04 & I-4 & Scoreboard & DL (latent) & N & N & N & --- (no trigger known) \\
minus-i05 & I-5 & Warp scheduler & DL & N & N & N & --- (no kernel built) \\
minus-i24 & I-24 & L1 I\$ & PERF & N & N & N & --- \\
minus-i30 & I-30 & L1 D\$ & DL/SDC & N & N & N & --- \\
minus-i39 & I-39 & L2 MSHR & DL (latent) & N & N & N & --- \\
minus-i43 & I-43 & L2 scheduler & SDC & N & N & N & --- \\
\bottomrule
\multicolumn{8}{@{}l@{}}{\footnotesize $^{a}$\,Exposed only at ResNet-18 scale and schedule-sensitive: the same RTL with a relocated-image
build of the same}\\
\multicolumn{8}{@{}l@{}}{\footnotesize workload does not trigger. $^{b}$\,The AMO defect trips a simulation assertion; synthesized hardware
executes a silent NOP.}\\
\multicolumn{8}{@{}l@{}}{\footnotesize All 18 variants built and ran the full suite; --- = no manifestation}\\
\multicolumn{8}{@{}l@{}}{\footnotesize observed (reachability per the formal campaign; i04, i39 latent).}\\
\end{tabular}
\end{table*}

\paragraph{End-to-end workload checking exposes 2 of 18 sampled
variants.} Under the suite as application-level validation would run
it---workloads to completion, final outputs checked---exactly two
variants are caught, both liveness failures: minus-i56 deadlocks
LeNet-5's softmax (the defect fires only on the \texttt{regext}+
\texttt{vfcvt} pair inside \texttt{exp()}), and minus-i59 hangs one
ResNet-18 kernel under one of two image layouts.
\textbf{All seven sampled silent-data variants (i15, i17, i19, i21, i32,
i33, i57) escape end-to-end checking completely.} Six are never even
activated---the suite's layers never issue the instruction sequences or
machine-state transitions those defects need (the two with public
triggers require \texttt{mulhsu} and long integer division respectively);
the seventh, i57, is activated and corrupts one intermediate word, but
the error is masked before reaching the final-output oracle. \emph{Why
it matters:} the repaired tree passes this
exact suite (\S\ref{sec:correctness}); the missed variants pass it too,
observably indistinguishable.

\emph{minus-i56} shows how narrow a real trigger can be. The defect
truncates an 8-bit FPU destination-register index to 5 bits at a module
boundary, and nothing in the suite exercises the aliased range except
softmax's \texttt{exp()}---its \texttt{regext}$+$\texttt{vfcvt} pair is
the sole trigger among our kernels. The variant hangs predictably, mid-network, in
every LeNet-5 run. \emph{minus-i59} shows the opposite extreme: an MSHR
orphan-subentry leak that wedges an entire SM, fired by exactly one
kernel (ResNet-18 \texttt{k55}) under exactly one of two image layouts;
the relocated-image build of the same workload runs clean. A suite
marginally smaller, or marginally different, misses it entirely.

\paragraph{Denominator qualification.} Two of the eighteen counted
variants (minus-i04, minus-i39) revert \emph{latent} catalog findings---
mechanism confirmed in the formal model but with no known executable
trigger. Excluding them, the remaining sixteen revert
confirmed-reachable findings; excluding additionally the performance-only
variant (minus-i24), which no correctness oracle can see by
construction, leaves fifteen confirmed-reachable, correctness-relevant
variants. End-to-end checking exposes 2 of 16 (12.5\%) and 2 of 15
(13.3\%); the conclusion is unchanged under all three denominators.

\begin{figure}[t]
\centering
\resizebox{0.9\columnwidth}{!}{%
\begin{tikzpicture}[
  font=\footnotesize,
  stg/.style={draw, rounded corners=1.5pt, align=center, inner sep=2.6pt,
              fill=blue!5, line width=0.5pt, text width=58mm},
  verd/.style={draw, rounded corners=1.5pt, align=center, inner sep=2.6pt,
               line width=0.5pt, text width=58mm},
  arr/.style={-{Stealth[length=2.2mm]}, semithick}]
\node[stg] (b1) {\textbf{minus-i57 runs AlexNet \texttt{fc1}}\\one weight
word wrong: $x<0$};
\node[stg, below=3.4mm of b1] (b2) {\textbf{downstream layers
(\texttt{fc2}\,\dots, softmax)}\\$\mathrm{ReLU}(x)=0$---the error is
absorbed, not amplified};
\node[stg, below=3.4mm of b2] (b3) {\textbf{final network
output}\\bit-identical to the golden reference};
\node[verd, below=4mm of b3, fill=red!7] (v) {\textbf{verdicts on the
\emph{same} run}\\O1 completion: pass \quad O2 final output: pass\\
\textbf{O3 per-kernel: FAIL}---1 word, \texttt{fc1}};
\draw[arr] (b1) -- (b2);
\draw[arr] (b2) -- (b3);
\draw[arr] (b3) -- (v);
\end{tikzpicture}}
\caption{I-57 as a worked escape. The identical run passes O1 and O2
and fails O3; nothing about the workload changes---only the checker's
granularity does.}
\label{fig:i57}
\end{figure}
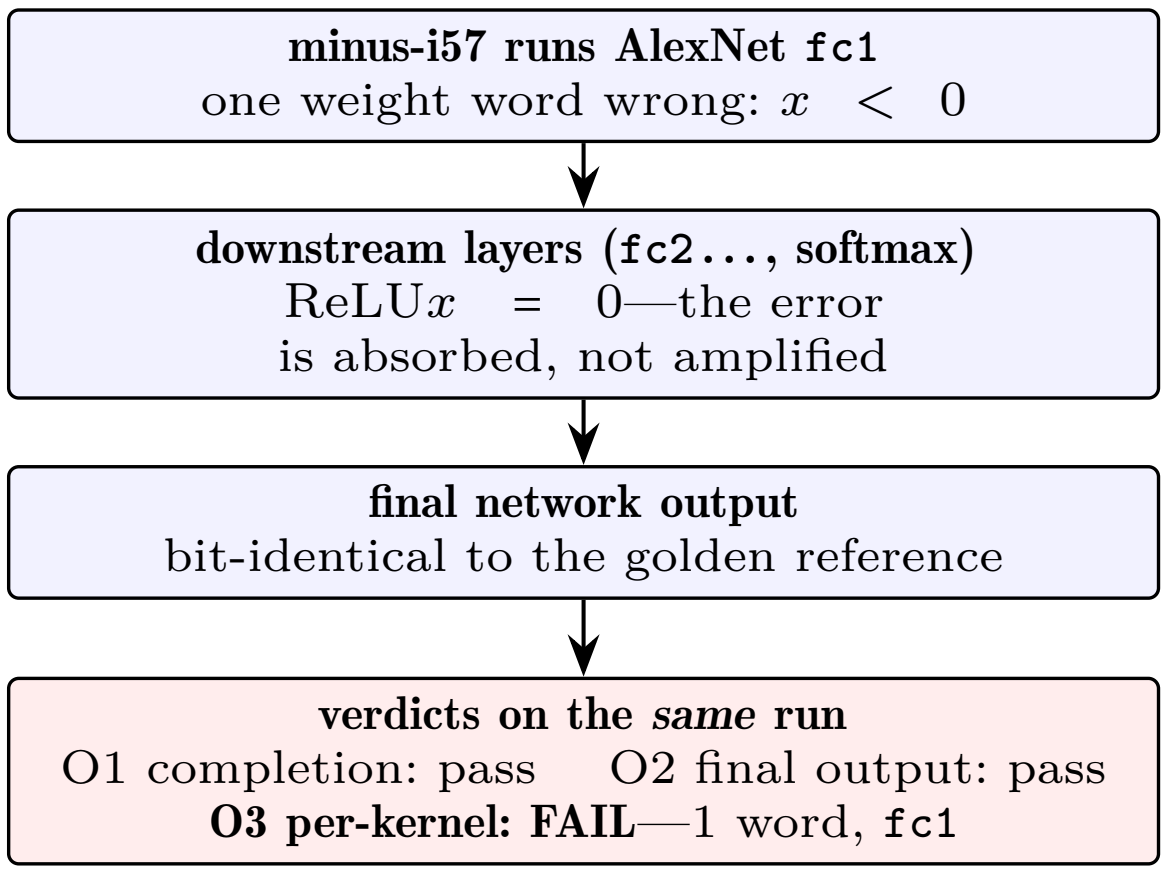

\paragraph{Oracle granularity decides the escape rate: the I-57 case.}
minus-i57's only footprint in a 20-kernel, 109.5M-cycle AlexNet run is
one displaced word in \texttt{fc1}. The error is real, reaches
the per-kernel boundary, and is masked before the final-output
boundary:
\begin{center}
\emph{wrong value} $x<0$ \;$\rightarrow$\; $\mathrm{ReLU}(x)=0$
\;$\rightarrow$\; \emph{final output unchanged}.
\end{center}
The defect is invisible at O1 and O2, and caught at O3 without any
directed test, purely because the checker compares per-kernel outputs;
the same variant passes LeNet-5 13/13 and \texttt{vecadd} outright.
Silent data corruption can be masked by downstream computation, and
whether validation sees it depends on the oracle, not on more cycles of
the same workload. Figure~\ref{fig:i57} replays the case end to end.

\paragraph{The rows the suite never lights up.}
The remaining rows of Table~\ref{tab:oracle} are instructive in the
negative. Two variants revert \emph{latent} findings (i04, i39):
formally demonstrated mechanisms with no known integrated trigger,
so every
oracle reads ``---'' no matter how it is scored---they are invisible to
any validation that needs an executable witness. i24 is
performance-only: it changes no functional result, so correctness
oracles are blind to it by construction (a latency oracle would be
needed). i26 is a cache-protocol defect whose reversion is not
independently compilable, and i30 (dual-class DL/SDC) simply never
manifested under any workload we ran---its directed trigger, like
i43's, was not built in time for this campaign. These rows illustrate
cases that this workload-validation campaign cannot rank by correctness
outcome alone.

\paragraph{Directed kernels are trigger controls, not a discovery
method.} Ten counted variants have dedicated defect-specific kernels and
all ten reproduce their target (7 wrong-data, 2 hangs, 1 assertion);
two further variants (i56, i59) are reproduced naturally by workload
kernels (\S\ref{sec:method}). This is unsurprising---written against known defects, they confirm
the reversion carries the defect but demonstrate no discovery power. Conversely, five counted variants (i05, i24, i30, i39, i43)
show no manifestation under any workload we ran, and i04 is a formally
demonstrated race with no known integrated trigger; only formal
analysis identified these six.

\paragraph{Costs and reproducibility.} Per variant: $\approx$35\,min
build plus 5--70 min of workload simulation, so a full 18-variant pass
costs on the order of 15--30 machine-hours, dominated by the two large
chains; all manifestations reproduce bit-identically across reruns.

\begin{figure}[t]
\centering
\resizebox{0.75\columnwidth}{!}{%
\begin{tikzpicture}[
  font=\footnotesize,
  inp/.style={draw, rounded corners=1.5pt, align=center, inner sep=2.6pt,
              fill=blue!5, line width=0.5pt, text width=70mm},
  gate/.style={draw, rounded corners=1.5pt, align=center, inner sep=2.6pt,
               fill=orange!14, line width=0.6pt, text width=70mm},
  resb/.style={draw, rounded corners=1.5pt, align=center, inner sep=2.6pt,
               line width=0.5pt, text width=70mm},
  arr/.style={-{Stealth[length=2.2mm]}, semithick}]
\node[inp] (vars) {\textbf{18 minus-one variants} \emph{(each reverts
one repair of the 41-patch baseline)}};
\node[gate, below=4mm of vars] (A) {\textbf{Gate A: activated or
manifested under the suite?} Does any workload execute the defective
path or show a failure?};
\node[resb, below=3.2mm of A, fill=gray!12] (oa) {\textbf{No crossing of
Gate A is observed for 15 of 18:} \textbf{9} invisible to every
workload, and defect-specific trigger knowledge shows each required
condition is absent from the suite (i12, i15, i16, i17, i19, i21, i32,
i33, i60); \textbf{6} show no manifestation under our instrumentation,
and whether they activate remains unresolved (i04, i05, i24, i30, i39,
i43)};
\node[gate, below=3.2mm of oa] (B) {\textbf{Gate B: survives to $O$'s
boundary?} Does the error reach oracle $O$'s observation boundary?};
\node[resb, below=3.2mm of B, fill=red!7] (op) {\textbf{Gate B is
oracle-relative:} i57 survives to the per-kernel boundary (O3 catches
it, 1 word in \texttt{fc1}) but is masked before the final-output
boundary (O2 misses)};
\node[gate, below=3.2mm of op] (C) {\textbf{Gate C: compared there?} Does
oracle $O$ compare at that boundary?};
\node[resb, below=3.2mm of C, fill=olive!10] (oo) {\textbf{Gate C
admits 2} (both hangs): i56 LeNet-5 softmax hang; i59 ResNet-18
\texttt{k55} hang (schedule-sensitive)};
\draw[arr] (vars) -- (A);
\draw[arr] (A) -- (oa);
\draw[arr] (oa) -- (B);
\draw[arr] (B) -- (op);
\draw[arr] (op) -- (C);
\draw[arr] (C) -- (oo);
\end{tikzpicture}}
\caption{How the evidence partitions the 18 variants: activation,
oracle-relative survival, comparison. No crossing of Gate A is observed
for 15 of 18---for nine, trigger knowledge establishes non-activation,
while for six activation remains unresolved; i57 survives to the
per-kernel boundary but not the final-output boundary, so the oracle
alone decides whether it is caught; the two hangs are caught even at
O2. Detection($O$) $=$ Activation $\wedge$ Survival($O$) $\wedge$
Comparison($O$): a variant escapes if \emph{any} factor fails.}
\label{fig:anatomy}
\end{figure}
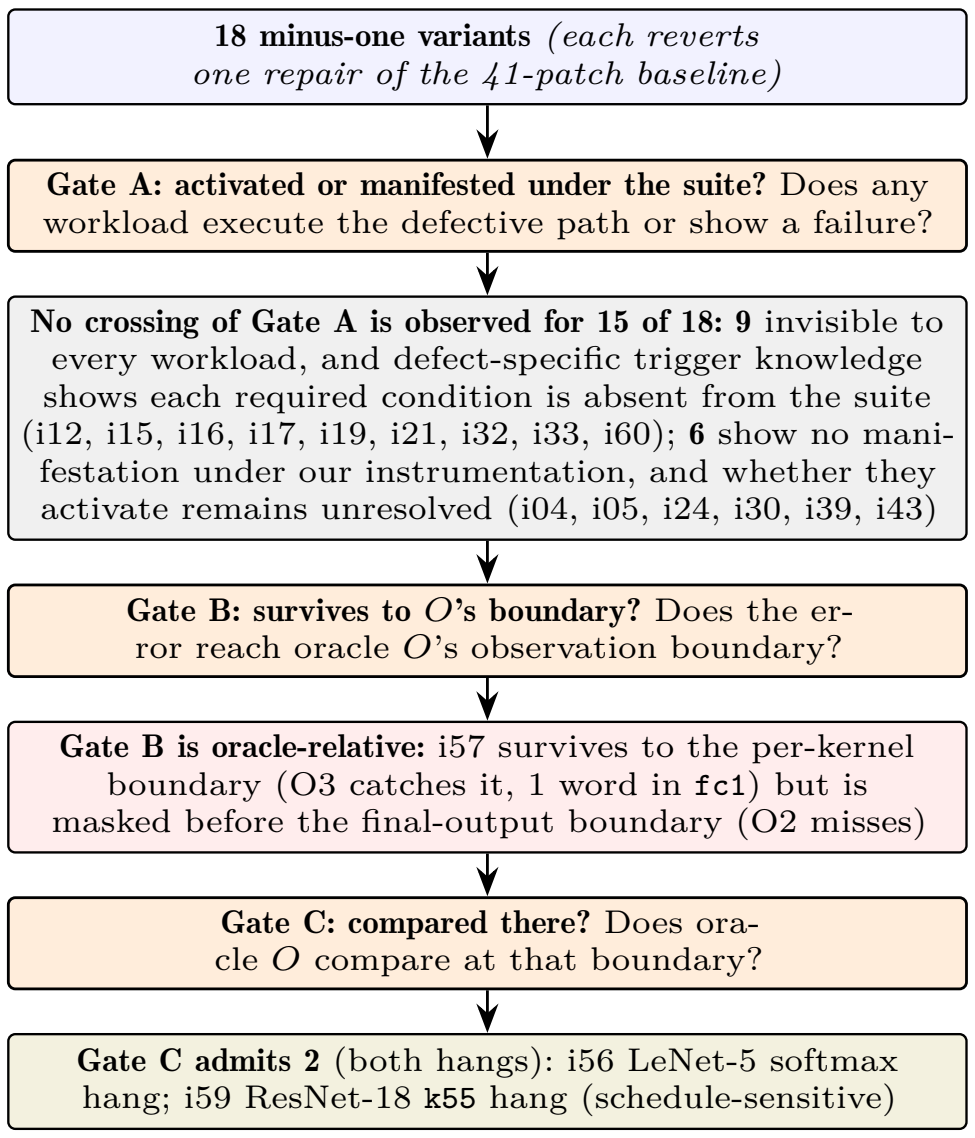

Figure~\ref{fig:anatomy} walks the outcome matrix gate by gate. The
first gate accounts for 15 of the 18 non-observations, and it filters
silently: the
nine suite-invisible variants \emph{pass} every workload at every oracle
level, and only their directed kernels prove the restored defect is
actually alive---without those trigger controls, a pass and a
not-activated defect are indistinguishable from the outside. The one
variant that fails survival for the O2 boundary (i57) shows why oracle
granularity, not workload volume, decides the escape rate: the same
109.5M-cycle AlexNet run that hides it at O2 exposes it at O3 with zero
additional simulation. Of the two variants that reach the last gate,
both are liveness failures---the one failure class an application can
hardly miss, because the program simply never finishes.

\paragraph{What would have caught the escapes.}
Mapping each escape to the practice that catches it sharpens the
complementarity claim. The nine suite-invisible variants yield to
directed trigger kernels (or to formal reachability, which found them in
the first place); i57 yields to any oracle finer than final outputs; the
two hangs were caught by exactly this suite---one at 9.5M-cycle LeNet-5
scale, one only at 262M-cycle ResNet-18 scale; and the six
no-manifestation variants were exposed only by formal analysis in our
campaign. No single
practice covers the column.

\subsection{Complementarity: What Each Method Sees}
\label{sec:complement}
Three techniques played distinct, observed roles in this campaign. \emph{Formal analysis} found failures without executable
triggers: of the 14 sampled variants reverting prior-campaign
repairs, \textbf{none} is exposed at O2 by realistic workloads---the
two O2-visible variants (i56, i59) were themselves
workload-discovered. \emph{Workload simulation}
exposed failures the formal campaign had not covered: I-56 manifests in
application code (the \texttt{regext}+\texttt{vfcvt} sequence in
softmax's \texttt{exp()}); I-57 in a fill/response interleave seen once
in 1024 blocks; I-59 in one ResNet-18 kernel under one image layout; I-60 by a
synthetic stress kernel. \emph{Directed kernels} confirmed
known triggers and isolated mechanisms. \emph{Conversely},
\S\ref{sec:correctness} shows some repairs essential to
full-application execution---reverting i56 or i59 breaks a chain the
baseline completes bit-exactly. The concurrent campaign's history adds a caveat: one formally-checked
repair (i22) was retracted after regression exposed an untargeted
deadlock (\S\ref{sec:catalog}). 
\section{Threats to Validity}
\label{sec:threats}
\emph{Sampling.} Variants are a deliberate mechanism-diverse sample, not
a random one (\S\ref{sec:method}); rates are over the 18 counted
variants, and two patches could not be reverted independently.
\emph{Workload diversity.} The suite is DNN-heavy (three CNN chains plus
utility kernels); divider-, CSR-, and scheduler-family defects are
unlikely to be stressed by it, so the measured exposure may
underestimate a broader suite's.
\emph{Memory timing.} The behavioral memory has one deterministic
timing, and MSHR/cache defects are schedule-sensitive (minus-i59
triggers under one image layout and not another); exposure may shift
under different latency regimes.
\emph{FPGA scope.} Post-fit numbers come from the smallest routable
configuration (virtual pins, one constraint, one seed); the
default-width configuration has no fitted result. \emph{Harness integrity.}
During development we corrected a testbench memory-initialization
issue; all results here were regenerated from the corrected harness.
\emph{Golden trust.} The Spike-based reference flow could carry its
own errors; the Questa FSE cross-check bounds simulator- and
harness-specific risk but does not independently validate the
functional golden---a host-side model reference is the natural next
check. \emph{Oracle realism.} Our O3 oracle assumes
per-kernel golden references---realistic for these network-sized
workloads; where goldens are unavailable our flow stops at O2, a
restriction that cuts against workload validation, not for it. \emph{Single design, class
imbalance.} All rates characterize this defect population, this suite,
and this RTL; the classes are unevenly represented (liveness dominates
the caught cases, corruption the escapes), so ``2 of 18'' is a
property of this population, not a universal base rate. \emph{Effort asymmetry.} The $\approx$35\,min per-variant
cost assumes the suite and directed kernels already exist; from
scratch, the investment is larger.

\section{Related Work}
\label{sec:related}
\emph{Soft GPGPUs on FPGAs and post-repair validation.} FlexGrip, FGPU, and
MIAOW~\cite{flexgrip,fgpu,miaow} established open SIMT RTL for
FPGAs; Vortex~\cite{vortex} brings RISC-V; Langhammer and
Constantinides~\cite{langhammer} demonstrate a statically and dynamically
scalable soft GPGPU with full timing closure on Agilex-class devices.
Ventus itself has been deployed on four VU19P FPGAs at 16-SM
scale~\cite{ventus-iccd,ventus-tvlsi}. These lines report implementation
quality (area, $F_\mathrm{max}$, benchmarks); to our knowledge,
none takes a repaired design through end-to-end workload validation
against a controlled finding-and-repair corpus---the gap this paper
addresses.

\emph{Hardware fuzzing finds unknown defects---what if the defects are
already known?}
RFUZZ~\cite{rfuzz} brings coverage-directed fuzz testing to RTL;
DifuzzRTL~\cite{difuzzrtl} and TheHuzz~\cite{thehuzz} find CPU bugs by
differential fuzzing. FuzzGPU~\cite{fuzzgpu} generates SIMT programs
and has found 20 bugs (10 CVEs) in Vortex and in Ventus itself. These techniques \emph{search} for unknown defects;
we hold the defect set fixed and measure the \emph{detectors}---not how
to find more bugs, but how much of a controlled repair population a
given validation practice sees.

\emph{Defect-grounded assessment of verification: what stands in for
the defects?} The closest precedent is
Encarsia~\cite{encarsia}: it abstracts 177 real CPU bugs into
certified injection patterns and scores CPU fuzzers with
them---exposing about 40\%. GateTruth~\cite{gatetruth} audits
benchmark testbenches with synthetic mutants; VeriBugBench~\cite{veribugbench}
scales real-bug-derived mutation to thousands of instances and
measures fault observability; a UVM environment for
Vortex~\cite{simtuvm} closes functional coverage with lockstep
checkers. We differ in the grounding: we introduce no synthetic
fault---each variant restores pre-repair behavior by reverting an
actual repair patch---and we score realistic application-level
validation at three oracle levels, rather than fuzzers, testbenches,
or debuggers.

\emph{Hardware formal verification: what follows from the proof?} The
defect catalog comes from a bug-driven formal campaign on
Ventus~\cite{datepaper}; frameworks such as Kami~\cite{kami}
establish correctness of hardware models, but rarely price the
resulting repairs in implementation terms or measure what testing
would have caught---we supply both, plus evidence (i22) that formally
checked repairs still need regression validation.

\section{Reproducibility Statement}
The campaign is scripted end to end: the variant-construction script
reverts one named patch per build, and the chain checker of
Listing~\ref{lst:checker} scores every run. The anonymized artifact at
\artifacturl\ contains the build scripts, checker, and frozen variant
manifest, and reconstructs the repaired tree (upstream snapshot plus
41-patch manifest) end to end; it will be replaced by the public
repository upon publication.

\paragraph{Use of AI tools.}
AI assistance used in constructing the underlying formal-verification
corpus is disclosed separately in the concurrent study~\cite{datepaper}.
For the workload and FPGA experiments reported in this paper,
generative AI tools assisted in screening and summarizing simulation
logs and public issue reports and in drafting auxiliary analysis and
figure-generation scripts whose outputs were verified against simulator
results. All measurements and conclusions were
verified by the authors, who take full responsibility.

\section{Conclusion}
We closed the loop on a large formal-repair campaign for Ventus.
The repaired design executes 103 kernels
across three complete neural-network chains and \texttt{vecadd}
bit-exactly over $\approx$382M simulated cycles; on the original
upstream tree none of the three chains completes, and reverting the
corresponding repairs (i56, i59) reproduces two of those failures---
the repairs \emph{enable} these workloads. A reduced configuration
also routes and meets 50\,MHz setup on Agilex~5 under virtual pins
(post-fit delta: $+0.4\%$ ALMs, $+33$ M20Ks, $-8.1\%$
$F_\mathrm{max}$). The same corpus quantifies what ordinary
validation would have revealed: end-to-end checking exposes only
\textbf{two} of eighteen counted minus-one variants; all seven
silent-data-only variants escape---application passes evidence
integration, not defect-free RTL. The two studies delimit the
workflow: formal analysis supplied the 37-patch core but did not close
the DNN workloads alone; the workload suite alone would expose only 2
of 18 sampled repair reversions---neither alone was sufficient. Broader
suites beyond these CNN chains remain future work.

\section{Acknowledgment}
This work was supported by ``the Frontier Technology Research and Development
Program of Jiangsu Province'' under the grant number ``BF2025025''.

\end{document}